\documentclass[aps,preprint,amsmath,amssymb,amsfonts]{revtex4}
\usepackage{epsfig}
\usepackage{graphicx}
\usepackage{subfigure}
\usepackage{dcolumn}
\usepackage{bm}
\usepackage{amsthm}
\usepackage{enumitem}
\usepackage{slashed}
\usepackage{braket}
\usepackage{amsmath}
\usepackage{mathtools}

\makeatletter
\def\l@subsubsection#1#2{}
\makeatother

\newcommand{\del}{\partial}

\renewcommand{\Re}{\operatorname{Re}}

\newcommand{\diag}{\operatorname{diag}}

\newcommand{\bbR}{\mathbb{R}}

\newcommand{\calC}{\mathcal{C}}

\newcommand{\calO}{\mathcal{O}}

\newcommand{\calT}{\mathcal{T}}

\begin{document}

\title{The missing vertices of Higher-Spin Gravity}

\author{Jin Kozaki}
\email{jin.kozaki53@gmail.com}
\affiliation{Okinawa Institute of Science and Technology, 1919-1 Tancha, Onna-son, Okinawa 904-0495, Japan}

\author{Yasha Neiman}
\email{yashula@icloud.com}
\affiliation{Okinawa Institute of Science and Technology, 1919-1 Tancha, Onna-son, Okinawa 904-0495, Japan}

\date{\today}

\begin{abstract}
We consider type-A higher-spin (HS) gravity in Euclidean AdS\textsubscript{4}. Despite various formulations (Vasiliev, Fronsdal, lightcone), the theory's vertices beyond cubic order remain unknown, and their locality is disputed. In arXiv:2209.02185, a new formulation was proposed, with only cubic vertices, using Fronsdal fields and Didenko-Vasiliev (DV) particles -- perturbative versions of the theory's ``BPS black hole''. To complete the formulation, a new type of cubic vertex must be written, coupling two fields to a DV particle. Here, we partially achieve that goal. From gauge symmetry, we fix the missing vertex in transverse-traceless (TT) gauge, up to gauge-invariant pieces. We then guess that the simplest answer is in fact the full vertex (packaged together with the relevant minimal-coupling diagram). For scalar fields, we verify the guess holographically, by recovering the boundary correlator. As anticipated, the new vertex involves an infinite tower of derivatives, but its non-locality is confined within the AdS radius. In fact, at least in the scalar case, the locality structure can be made manifest by expressing the vertex's contribution as a contour deformation of an already-known diagram.
\end{abstract}

\maketitle
\newpage

\section{Introduction} \label{sec:intro}

\subsection{Higher-Spin Gravity and the quartic challenge} \label{sec:intro:challenge}

Type-A Higher-Spin Gravity in $D=4$ spacetime dimensions is the interacting theory of an infinite tower of parity-even massless fields, one for each integer spin. It can be thought of as a larger cousin of supergravity, or as a smaller cousin of string theory. Like string theory, it has a proposed boundary dual \cite{Klebanov:2002ja,Sezgin:2002rt,Sezgin:2003pt,Giombi:2012ms} within AdS/CFT \cite{Maldacena:1997re,Gubser:1998bc,Witten:1998qj,Aharony:1999ti}: the free $U(N)$ vector model of $N$ complex scalar fields $\varphi^I$ ($I=1,\dots,N$). A truncated ``minimal'' version of the theory contains only even spins in the bulk, with the boundary $U(N)$ color group expanding to $O(2N)$. Remarkably, the above holographic duality, both minimal \cite{Anninos:2011ui} and non-minimal \cite{Lang:2026inn}, can be extended from AdS to de Sitter space, offering a window into 4d quantum gravity with positive cosmological constant. In the present paper, we consider for simplicity the theory in Euclidean AdS.

Unfortunately, the existence of HS Gravity as a well-defined theory remains contested. At the free-field level, the theory was described long ago by Fronsdal \cite{Fronsdal:1978rb,Fronsdal:1978vb}, in terms of a totally-symmetric rank-$s$ tensor potential for every spin $s$. A proposal for the interacting field equations, originally meant as non-perturbatively complete, was famously given by Vasiliev \cite{Vasiliev:1990en,Vasiliev:1992av}, in an ``unfolded'' differential-form formalism involving many auxiliary variables. However, a failed attempt \cite{Boulanger:2015ova} to extract physical interaction vertices has shown that some key ingredients are missing from Vasiliev's original prescription. Later efforts \cite{Gelfond:2018vmi,Didenko:2018fgx,Didenko:2019xzz,Gelfond:2019tac} have achieved a working prescription for extracting cubic vertices, but the quartic order and beyond remain open. Meanwhile, two different approaches have converged on the same level of success. First, the cubic vertices in the Fronsdal formalism were reconstructed holographically from the known boundary correlators \cite{Bekaert:2015tva,Sleight:2016dba}. Second, the cubic vertices in a lightcone formalism were found, first in flat spacetime \cite{Bengtsson:1983pd,Fradkin:1991iy}, and then in (A)dS \cite{Metsaev:2018xip,Kozaki:2025jrj,Kozaki:2026rdc}. Taking a chiral half of these cubic vertices, one can obtain a self-contained non-unitary theory, which has been described in both lightcone \cite{Metsaev:1991nb,Ponomarev:2016lrm,Skvortsov:2018jea,Skvortsov:2018uru,Kozaki:2025jrj,Kozaki:2026rdc} and unfolded \cite{Vasiliev:1992av,Didenko:2020bxd,Gelfond:2021two,Sharapov:2022faa,Sharapov:2022awp,Didenko:2022qga} formalisms.

Thus, we now have a number of derivations of HS Gravity's cubic vertices, all in beautiful agreement with each other. However, within each of the above approaches, the quartic vertices and beyond remain a daunting challenge (for the state of the art in the Fronsdal-formalism holographic reconstruction, see \cite{Bekaert:2014cea,Bekaert:2015tva}; in the Vasiliev approach, see \cite{Vasiliev:2022med,Vasiliev:2023yzx,Kirakosiants:2025gpd}; for some flat-space lightcone discussions, see \cite{Ponomarev:2016lrm,Serrani:2026dbs}). In addition to the problem of finding the actual vertices, there is a general concern about their locality, noted most famously in \cite{Sleight:2017pcz} (and recently revisited in \cite{Neiman:2023orj}). Since the theory involves infinitely many massless fields interacting at all orders in derivatives, it was always expected to be non-local at distances smaller than the AdS radius (and thus completely non-local in flat spacetime; an exception is the non-unitary chiral theory, which is local). The concern crystallized in \cite{Sleight:2017pcz} is that the non-locality is more severe, extending to infinite distance scales, and rendering the theory non-predictive. We highlight this issue here not to make any definitive statement about it, but to emphasize that the very existence of a sensible HS Gravity beyond cubic order should not be taken for granted.

\subsection{A cubic-exact formulation}

Against this background, an alternative formulation of HS Gravity was proposed in \cite{Neiman:2022enh}, building on earlier work in \cite{Neiman:2017mel,David:2020fea,Lysov:2022zlw,Lysov:2022nsv}. This formulation is in the language of Fronsdal fields in traceless gauge \cite{Skvortsov:2007kz,Campoleoni:2012th}, but with some novel elements. It employs a non-standard set of diagrammatic rules \cite{Neiman:2022enh}, intermediate between those of field theory and string theory. These rules are inherited from the free vector model on the boundary, which, due to its special structure, admits a ``single-trace OPE'': all correlators can be constructed from the \emph{cubic} correlators of \emph{single-trace} operators. Here, the single-trace operators include the local spin-$s$ currents at a boundary point $\ell$, which schematically read $J^{(s)}_{\mu_1\dots\mu_s}(\ell) \sim \bar\varphi_I(\ell)\overleftrightarrow{\del_{\mu_1}}\dots\overleftrightarrow{\del_{\mu_s}}\varphi^I(\ell)$, and are dual to the bulk Fronsdal fields $h_{\mu_1\dots\mu_s}(x)$. However, we must crucially include also the \emph{bilocal} single-trace operator $\calO(\ell,\ell') \sim \bar\varphi_I(\ell')\varphi^I(\ell)$, which is the non-perturbative completion of the tower of $J^{(s)}$. As observed in \cite{David:2020fea,Lysov:2022zlw}, the bulk dual of this bilocal is a geodesic worldline charged under the HS fields of all spins, in the same BPS-like pattern as the Didenko-Vasiliev ``black hole'' \cite{Didenko:2008va,Didenko:2009td}. We thus refer to this bulk object as a \emph{Didenko-Vasiliev (DV) particle}.

The formulation of \cite{Neiman:2022enh} involves three types of interaction vertices. First, there's the minimal coupling \cite{David:2020fea} between a DV particle and a Fronsdal field, which can be thought of as a ``quadratic'' vertex. Second, there is the celebrated Sleight-Taronna vertex $V_{\text{ST}}^{(s_1,s_2,s_3)}$ \cite{Sleight:2016dba} between three Fronsdal fields $h_1,h_2,h_3$ with spins $s_{1,2,3}$, extended as in \cite{Lysov:2022nsv} from transverse-traceless (TT) to general traceless gauge. Third, there's a novel cubic vertex $V^{(s_1,s_2)}_{\text{new}}$, coupling a DV particle to \emph{two} Fronsdal fields. This vertex was defined in \cite{Lysov:2022nsv} in an indirect holographic sense, as the missing piece that, combined with other bulk diagrams, reproduces the boundary correlator $\langle J^{(s_1)}J^{(s_2)}\calO\rangle$. While $V^{(s_1,s_2)}_{\text{new}}$ can be non-local in principle, the analysis in \cite{Lysov:2022nsv} implies that its non-locality should be contained within $\sim 1$ AdS radius, both in the ``time'' direction along the DV worldline, and in the ``radial'' direction away from it. 

Thus, the formulation of \cite{Neiman:2022enh} solves both of the main concerns described in section \ref{sec:intro:challenge}. First, it does not involve vertices beyond cubic. Second, the vertices are all ``sufficiently local'', as per Vasiliev's original hopes. At this point, we should note the superficial similarity between \cite{Neiman:2022enh} and some other works \cite{Das:2003vw,Aharony:2020omh,Cho:2026mjp}, also involving boundary bilocals and/or bulk worldlines. The feature that sets \cite{Neiman:2022enh} apart is precisely the insistence on bulk locality, in the above sense of non-localities being confined within $\sim 1$ AdS radius. In particular, the worldline dual to the boundary bilocal has a specific location in the bulk, and can only interact with fields at/near that location.

What's missing from \cite{Neiman:2022enh} is an explicit bulk expression for the vertices $V^{(s_1,s_2)}_{\text{new}}$. In the present paper, we take up this task. 

\subsection{Summary and structure of the paper}

In principle, the missing vertex $V^{(s_1,s_2)}_{\text{new}}$ can be found from holographic reconstruction, as was done by Sleight and Taronna \cite{Sleight:2016dba} for their cubic vertex $V_{\text{ST}}^{(s_1,s_2,s_3)}$. However, we found more success with a different, purely-bulk approach: we constrain, and ultimately guess, the form of $V^{(s_1,s_2)}_{\text{new}}$ by studying the \emph{gauge variation} of the known $V_{\text{ST}}^{(s_1,s_2,s_3)}$ \emph{in the presence of a DV-particle source}, where the spin $s_3$ is the one emitted by the DV particle, and is summed over. After introducing the formalism and the known vertices in section \ref{sec:known}, we compute this gauge variation in section \ref{sec:gauge}, keeping for simplicity the two external fields $h_1,h_2$ in TT gauge. As a non-trivial consequence of summing over spins $s_3$, the variation can be compensated by an interaction of the fields $h_1,h_2$ with the DV worldline. We then make a conjecture: the simplest possible expression that cancels the gauge variation gives the \emph{entire} interaction of $h_1,h_2$ with the worldline -- both via separate minimal couplings, and via the sought-after joint vertex $V^{(s_1,s_2)}_{\text{new}}$. 

In the remaining two sections, we examine and verify our conjecture for the specific case of scalar fields $s_{1,2}=0$. In section \ref{sec:locality}, we make explicit the non-locality structure of $V^{(0,0)}_{\text{new}}$, expressing it as an integral over a complex neighborhood of the DV worldline, and verifying that it is contained within $\sim 1$ AdS radius. In section \ref{sec:test}, we use this re-expression of $V^{(0,0)}_{\text{new}}$ to perform a bulk computation of the boundary correlator $\langle J^{(0)}J^{(0)}\calO\rangle$. We find that the correlator is reproduced correctly, verifying our guess for $V^{(0,0)}_{\text{new}}$. A remarkable aspect of this success is that the gauge-variation calculation of section \ref{sec:gauge} doesn't directly apply to spin-0. Rather, \emph{the analytic continuation to $s=0$ of the simplest expression that cancels the gauge variation for $s>0$} turns out to give the correct boundary correlator! This is reminiscent of the analytic continuation in helicity that, in the lightcone formalism, produces all non-abelian vertices from the abelian ones \cite{Kozaki:2026rdc}. 

Another remarkable aspect of the calculation in section \ref{sec:test} is that the bulk diagram with $V^{(0,0)}_{\text{new}}$ can be written as a \emph{contour deformation} of the (summed over spins) exchange diagram with $V_{\text{ST}}^{(0,0,s)}$. We conjecture that the same is true for arbitrary external spins $s_{1,2}$. This and other open questions are discussed in section \ref{sec:discuss}. 

\section{Review of the known ingredients} \label{sec:known}

In this section, we introduce the formalism and ingredients needed to start our search for the new vertex. For more details, we refer to section 2 of \cite{Lysov:2022nsv}. 

\subsection{Fronsdal fields in $EAdS_4$} \label{sec:known:Fronsdal}

Our spacetime is Euclidean AdS\textsubscript{4}, which we represent as a hyperboloid in flat 5d embedding space $\bbR^{1,4}$:
\begin{align}
	EAdS_4 = \left\{x^\mu\in\bbR^{1,4}\, |\, x_\mu x^\mu = -1, \ x^0 > 0 \right\} \ , \label{eq:EAdS}
\end{align}
where the metric of $\bbR^{1,4}$ is $\eta_{\mu\nu} = \diag(-1,1,1,1,1)$. The 4d metric of $EAdS_4$ at a point $x^\mu$ reads:
\begin{align}
   g_{\mu\nu}(x) = \eta_{\mu\nu} - \frac{x_\mu x_\nu}{x\cdot x} \ . \label{eq:g}
\end{align}
 For every spin $s$, the Fronsdal field $h_{\mu_1\dots\mu_s}(x)$ is a totally-symmetric tensor, generalizing the electromagnetic potential ($s=1$) and gravitational metric perturbation ($s=2$). We encode such tensors as polynomials in an auxiliary vector $u^\mu$:
\begin{align}
	h(x,u) = \frac{1}{s!}\,u^{\mu_1}\!\dots u^{\mu_s}h_{\mu_1\dots\mu_s}(x) \ . \label{eq:h}
\end{align}
An efficient modern approach \cite{Biswas:2002nk,Sleight:2016dba} is to treat both $x$ and $u$ as freely-varying vectors in $\bbR^{1,4}$. This will allow us to work with flat $\bbR^{1,4}$ derivatives, instead of curved covariant derivatives on $EAdS_4$. We thus introduce the flat 5d derivatives $\del^\mu_x$ and $\del_u^\mu$ w.r.t. $x^\mu$ and $u^\mu$ respectively. We impose a constraint $x\cdot\del_u$ keeping $h_{\mu_1\dots\mu_s}(x)$ tangential to $EAdS_4$, and a scaling rule $x\cdot\del_x$ that defines its behavior away from $x\cdot x = -1$. We also note that $u\cdot\del_u$ counts the number of indices in $h_{\mu_1\dots\mu_s}(x)$. The polynomials $h(x,u)$ thus have the properties:
\begin{align}
   (u\cdot \del_u)h = s h \ ; \quad (x\cdot\del_u)h = 0 \ ; \quad (x\cdot\del_x)h = -(s+1) h \ . \label{eq:h_tensor_properties}
\end{align}
Note that the trace of a tensor is described by the operator $\del_u\cdot\del_u$, while a pure-trace piece is given by a factor of $g_{\mu\nu}u^\mu u^\nu$. In this paper, the fields $h_{\mu_1\dots\mu_s}(x)$ are always traceless, which can be viewed as either a gauge choice or a self-contained framework \cite{Skvortsov:2007kz,Campoleoni:2012th}:
\begin{align}
  (\del_u\cdot\del_u) h = 0 \ . \label{eq:trace_h}
\end{align}
Generally, $EAdS_4$ covariant differential operators are given by their flat $\bbR^{1,4}$ counterparts, plus some correction involving the extra radial direction. A particularly simple case is the $EAdS_4$ covariant divergence. For traceless fields, it takes the flat form $\del_u\cdot\del_x$, with no corrections. 

The fields $h(x,u)$ are gauge potentials, subject to gauge transformations parameterized by totally-symmetric \& traceless rank-$(s-1)$ tensors $\Lambda(x,u)$:
\begin{align}
	(u\cdot \del_u)\Lambda = (s-1) \Lambda \ ; \quad (x\cdot\del_u)\Lambda = 0 \ ; \quad (x\cdot\del_x)\Lambda = -s \Lambda \ ; \quad (\del_u\cdot\del_u)\Lambda = 0 \ . \label{eq:Lambda_tensor_properties}
\end{align}
The linearized gauge transformation shifts $h(x,u)$ by a symmetrized covariant gradient of $\Lambda(x,u)$, which reads:
\begin{align}
	\delta h = \left(u\cdot\del_x + (2s-1)\frac{u\cdot x}{x\cdot x} \right) \Lambda \ . \label{eq:gauge_transformation}
\end{align}
To preserve the tracelessness \eqref{eq:trace_h} of $h(x,u)$, the gauge parameters $\Lambda(x,u)$ must have vanishing divergence:
\begin{align}
	(\del_u\cdot\del_x)\Lambda = 0 \ . \label{eq:div_Lambda} 
\end{align}
Taking two spacetime derivatives of $h(x,u)$, we can construct a linearized gauge-invariant curvature, which generalizes the $s=2$ Ricci tensor to all spins. This is the Fronsdal tensor $F(x,u)$, given by:
\begin{align}
   F = \left(-\del_x\cdot\del_x + \left(u\cdot\del_x + (2s-1)\frac{u\cdot x}{x\cdot x} \right)(\del_u\cdot\del_x)\right)h \ . \label{eq:Fronsdal}
\end{align}
$F(x,u)$ is a totally-symmetric rank-$s$ tensor like $h(x,u)$, but it is not in general traceless. Instead, it is \emph{double-traceless}, i.e. its second trace $(\del_u\cdot\del_u)^2$ vanishes. Overall, it satisfies:
\begin{align}
  (u\cdot \del_u)F = sF \ ; \quad (x\cdot\del_u)F = 0 \ ; \quad (x\cdot\del_x)F = -(s+3)F \ ; \quad (\del_u\cdot\del_u)^2 F = 0 \ . \label{eq:F_tensor_properties}
\end{align}
We note the trace of $F(x,u)$ is proportional to the second divergence of the potential $h(x,u)$:
\begin{align}
  (\del_u\cdot\del_u)F = 2(\del_u\cdot\del_x)^2 h \ . \label{eq:trace_F}
\end{align}
The free field equation for Fronsdal fields is simply $F(x,u)=0$. Equivalently, in the \emph{inhomogeneous} linear field equation, the Fronsdal tensor $F_{\mu_1\dots\mu_s}(x)$ is proportional to the spin-$s$ source current (up to a change in the numerical coefficient of the trace piece, just as in the Einstein equation). For source-free fields with $F=0$, we can specialize further from traceless gauge to transverse-traceless (TT). This imposes the following restrictions on the potential $h(x,u)$ and the residual gauge transformations:
\begin{gather}
	(\del_u\cdot\del_x) h = 0 \ ; \label{eq:h_TT} \\
	\left(\del_x\cdot\del_x + \frac{2(2s-1)}{x\cdot x} \right)\Lambda = 0 \ . \label{eq:Lambda_TT}
\end{gather}

\subsection{Sleight-Taronna cubic vertex} \label{sec:known:ST}

Let us now review the Sleight-Taronna vertex \cite{Sleight:2016dba}, which describes the cubic interactions of Fronsdal fields in type-A HS Gravity. In general, a cubic vertex is described by a tri-linear functional of the form:
\begin{align}
	\begin{split}
	S_{\text{ST}}^{(s_1,s_2,s_3)}[h_1,h_2,h_3] = -\int_{EAdS_4}&d^4x\,V_{\text{ST}}^{(s_1,s_2,s_3)}(\del_{x_1},\del_{u_1};\del_{x_2},\del_{u_2};\del_{x_3},\del_{u_3}) \\
	&\times h_1(x_1,u_1)h_2(x_2,u_2)h_3(x_3,u_3)\Big|_{x_1=x_2=x_3=x} \ .
	\end{split} \label{eq:S_cubic}
\end{align}
The ingredients of this expression are as follows:
\begin{itemize}
  \item The functions $h_i(x,u)$ with $i=1,2,3$ are three Fronsdal fields with spins $s_i$. In the full action, one should also symmetrize over permutations of the $1,2,3$ labels. The individual permutations become separately meaningful if we add color to the bulk fields (which corresponds to adding flavor in the boundary CFT).
  \item We integrate over the $EAdS_4$ hyperboloid $x\cdot x = -1$. This can be realized as an $\bbR^{1,4}$ integral via:
  \begin{align}
  	\int_{EAdS_4}d^4x\,\big(\dots\big) = 2\int d^5x\,\delta(x\cdot x + 1)\,\big(\dots\big) \ . \label{eq:int_4d_5d}
  \end{align}
  \item The cubic vertex itself is given by the differential operator $V^{(s_1,s_2,s_3)}_{\text{ST}}(\del_{x_1},\del_{u_1};\del_{x_2},\del_{u_2};\del_{x_3},\del_{u_3})$. Here, the $\del^\mu_{u_i}$ derivatives expose the tensor indices of the $i$'th field, before contracting them appropriately into a scalar. Thus, $V^{(s_1,s_2,s_3)}_{\text{ST}}$ should contain $s_i$ factors of $\del^\mu_{u_i}$. The $\del^\mu_{x_i}$ are spacetime derivatives acting on the $i$'th field; after all derivatives are performed, we set all the spacetime coordinates $x_i^\mu$ equal. Since the derivatives act in all directions of the $\bbR^{1,4}$ embedding space, it is important that we extend the fields $h_i(x,u)$ away from the $x\cdot x = -1$ hyperboloid, via the $x\cdot\del_x$ scaling from \eqref{eq:h_tensor_properties}.
\end{itemize}
The specific cubic vertex discovered in \cite{Sleight:2016dba} is given by the remarkably simple formula:
\begin{align}
	V_{\text{ST}}^{(s_1,s_2,s_3)} = c_{s_1,s_2,s_3}\Big(Y_{12}^{s_1}Y_{23}^{s_2}Y_{31}^{s_3} + (-1)^{s_1+s_2+s_3}Y_{13}^{s_1}Y_{21}^{s_2}Y_{32}^{s_3}\Big) \ , \label{eq:V_ST}
\end{align}
where the coupling constants $c_{s_1,s_2,s_3}$ read:
\begin{align}
	c_{s_1,s_2,s_3} = \frac{8\!\left(i\sqrt{2}\right)^{s_1+s_2+s_3}}{\sqrt{2N}\,\Gamma(s_1+s_2+s_3)} \ , \label{eq:c}
\end{align}
and $Y_{ij}$ is the contraction of a tensor index on field $i$ with a spacetime derivative on field $j$:
\begin{align}
	Y_{ij} = \del_{u_i}\cdot\del_{x_j} \ . \label{eq:Y}
\end{align}
Here, we performed the straightforward extension from even spins in \cite{Sleight:2016dba,Lysov:2022nsv} to all integer spins. The sum over the two cyclic orderings in \eqref{eq:V_ST} ensures that the vertex is gauge-invariant for source-free fields not only in TT gauge, but in general traceless gauge \cite{Lysov:2022nsv}. The relative sign factor in \eqref{eq:V_ST} implies that any vertices with odd total spin $s_1+s_2+s_3$ cancel when summed over permutations of $1,2,3$, unless we add color to the bulk fields.

The cubic-scalar case $s_1=s_2=s_3=0$ has a well-understood singularity: the coupling in \eqref{eq:V_ST} vanishes, but the bulk integral in \eqref{eq:S_cubic} diverges. Through dimensional regularization, one can show that the answer is given by a finite boundary term.

\subsection{Didenko-Vasiliev particle}

We now recall the basic properties of the Didenko-Vasiliev (DV) particle. This can be viewed as a particular charged source for the Fronsdal fields $h(x,u)$, that lives on a geodesic worldline. Before discussing these fields, we briefly review the geometry of geodesics in $EAdS_4$. In this subsection, all bulk coordinates $x^\mu$ are taken to lie on the $EAdS_4$ hyperboloid $x\cdot x = -1$. One can extend all fields beyond $x\cdot x = -1$ if desired, using the $x\cdot\del_x$ scaling laws from section \ref{sec:known:Fronsdal}.

A geodesic $\gamma$ in $EAdS_4$ is a hyperbola in $\bbR^{1,4}$. Its asymptotes (equivalently, its boundary endpoints) are two lightrays through the origin in $\bbR^{1,4}$, defined by two future-pointing lightlike vectors $\ell^\mu,\ell'^\mu$, which we normalize as $\ell\cdot\ell' = -1/2$. The points along the geodesic can be parameterized as:
\begin{align}
	\gamma(\ell,\ell'):\quad x^\mu(\tau) = e^\tau \ell^\mu + e^{-\tau}\ell'^\mu \ , \label{eq:geodesic}
\end{align}
where $\tau$ is a proper-length parameter. In $\bbR^{1,4}$, the geodesic \eqref{eq:geodesic} is just the intersection of the $x\cdot x = -1$ hyperboloid with the 2d plane spanned by $\ell^\mu,\ell'^\mu$. Accordingly, a delta function $\delta^3_\gamma(x)$ that localizes $x\in EAdS_4$ on the geodesic can be defined simply as the flat 3d delta function in $\bbR^{1,4}$ with support on the $(\ell,\ell')$ plane. The unit tangent to the geodesic is given by:
\begin{align}
	t^\mu(\tau) = e^\tau \ell^\mu - e^{-\tau}\ell'^\mu \ . \label{eq:t_0}
\end{align}
We now introduce the DV particle, whose worldline is the geodesic \eqref{eq:geodesic}. The particle is charged under the HS fields of all spins $s$, with charges:
\begin{align}
	Q_{(s)} = \frac{4(i\sqrt{2})^s}{\sqrt{2N}} \ . \label{eq:Q}
\end{align}
Its linear minimal coupling to the Fronsdal field $h(x,u)$ of each spin $s$ is described by the action:
\begin{align}
	S^{(s)}_{\text{min}}[h(x,u);\gamma] = -Q_{(s)}\int_\gamma d\tau\,h_{\mu_1\dots\mu_s}(x)\,t^{\mu_1}\dots t^{\mu_s} = -s!\,Q_{(s)}\int_\gamma d\tau\,h\big(x(\tau),t(\tau)\big) \ . \label{eq:S_min}
\end{align}
This coupling generates a Fronsdal curvature $F(x,u)$ of each spin $s$ that is concentrated on the worldline $\gamma$, i.e. proportional to the delta function $\delta_\gamma^3(x)$. These Fronsdal curvatures can be expressed in terms of the \emph{traceless parts} $\calT_{\mu_1\dots\mu_p}(x)$ of the rank-$p$ symmetric $EAdS_4$ tensors $t_{\mu_1}\dots t_{\mu_p}$ at $x$:
\begin{align}
	\begin{split}
		\calT^{(p)}(x,u) &\equiv \frac{1}{p!}u^{\mu_1}\!\dots u^{\mu_p}\calT_{\mu_1\dots\mu_p}(x) = \frac{1}{p!}u^{\mu_1}\!\dots u^{\mu_p}\big(t_{\mu_1}\dots t_{\mu_p} - \text{4d traces}\big) \\
		&= \frac{1}{p!}\sum_{n=0}^{\lfloor p/2 \rfloor} \binom{p-n}{n}\left(-\frac{1}{4}g_{\mu\nu}(x)u^\mu u^\nu \right)^n (t\cdot u)^{p-2n} \ .
	\end{split} \label{eq:T}
\end{align}
The spin-$s$ Fronsdal curvatures now take the form:
\begin{align}
	F(x,u) = Q_{(s)}\,\delta^3_\gamma(x)\left(\calT^{(s)}(x,u) - \frac{1}{4}\,g_{\mu\nu}u^\mu u^\nu\times\left\{
	\begin{array}{cl}
		0 & \quad s<2 \\
		\frac{1}{s(s-1)}\,\calT^{(s-2)}(x,u) & \quad s\geq 2
	\end{array} \right.
	 \right) \ . \label{eq:DV_F}
\end{align}
Here, the first term is the traceless part of $F(x,u)$, while the second term is its trace part. The proportionality pattern \eqref{eq:Q} between charges of different spins translates into a proportionality between the traceless part of $F(x,u)$ at each spin $s$ and its trace part at spin $s+2$.

Let us now write down the potential $h(x,u)$ that corresponds to the Fronsdal curvature \eqref{eq:DV_F}. This will require some geometric definitions at bulk points $x\in EAdS_4$ away from the geodesic $\gamma(\ell,\ell')$. The distance of $x$ from the geodesic can be parameterized by the function:
\begin{align}
	R(x;\ell,\ell') = \sqrt{4(\ell\cdot x)(\ell'\cdot x) - 1} \ . \label{eq:R}
\end{align}
This is nothing but the flat $\bbR^{1,4}$ distance between $x^\mu$ and the $(\ell,\ell')$ plane. It is related to the geodesic $EAdS_4$ distance $\chi$ as $R = \sinh\chi$. We further define the following pair of $EAdS_4$ vectors at $x$:
\begin{align}
	t_\mu(x;\ell,\ell') &= \frac{1}{2}\left(\frac{\ell'_\mu}{\ell'\cdot x} - \frac{\ell_\mu}{\ell\cdot x} \right) \ ; \label{eq:t} \\
	n_\mu(x;\ell,\ell') &= \frac{1}{R}\left(x_\mu + \frac{1}{2}\left(\frac{\ell_\mu}{\ell\cdot x} + \frac{\ell'_\mu}{\ell'\cdot x} \right)\right) \ . \label{eq:n}
\end{align}
Here, $n^\mu(x;\ell,\ell')$ points radially away from the $\gamma(\ell,\ell')$ geodesic. $t^\mu(x;\ell,\ell')$ is a generalization of the unit tangent \eqref{eq:t_0} away from the geodesic, pointing ``parallel to'' $\gamma(\ell,\ell')$ everywhere, in the sense of parallel transport along $n^\mu$. These vectors satisfy the scalar products:
\begin{align}
	t\cdot x = n\cdot x = t\cdot n = 0 \ ; \quad t\cdot t = n\cdot n = \frac{1}{1+R^2} \ . \label{eq:t_n_products}
\end{align}
We then construct a \emph{complex null} vector in the $(t,n)$ plane, which remains constant along itself:
\begin{align}
	k^\mu(x;\ell,\ell') = t^\mu + in^\mu \ ; \quad k\cdot k = 0 \ ; \quad (k\cdot\del_x)k_\mu = 0 \ . \label{eq:k}
\end{align}
The complex lines $x^\mu\to x^\mu + ak^\mu$ are null geodesics, both in $\bbR^{1,4}$ and in $EAdS_4$. In Lorentzian signature, $k^\mu$ would be real, and these lines would be radial lightrays emanating from $\gamma(\ell,\ell')$.

The spin-$s$ Fronsdal potential of the DV particle at a measurement point $x$ can now be written in terms of the distance function $R$ and null vector $k^\mu$:
\begin{align}
	h(x,u) = \frac{Q_{(s)}}{4\pi R}\times\left\{
	\begin{array}{cl}
		1 & \qquad s=0 \\
		\displaystyle \frac{(u\cdot k)^s}{2^{s-1}s!} & \qquad s>0
	\end{array} \right. \ . \label{eq:DV_h}
\end{align}
Finally, we note a useful rewriting of the traceless tensors \eqref{eq:T} on the geodesic. This is obtained by introducing a ``radial'' unit vector $n^\mu$, as in \eqref{eq:t_n_products}. On the geodesic, i.e. at $R=0$, we cannot use $n^\mu$ from \eqref{eq:n}, since its direction is ill-defined. However, we can \emph{average} $n^\mu$ over the unit 2-sphere of directions orthogonal to $t^\mu$ and $x^\mu$, and write:
\begin{align}
	\calT^{(p)}(x,t,u) = \frac{p+1}{2^p p!}\big\langle (k\cdot u)^p \big\rangle \ , \label{eq:T_average}
\end{align} 
where $k^\mu = t^\mu + in^\mu$ is again the null vector constructed from \eqref{eq:k}, and $\langle\ldots\rangle$ refers to averaging $n^\mu$ over the 2-sphere.

\subsection{Structure of the $\langle JJ\calO\rangle$ correlator}

We now review the decomposition of the local-local-bilocal boundary correlator $\big\langle J^{(s_1)}(\ell_1)J^{(s_2)}(\ell_2)\calO(\ell_3,\ell_3')\big\rangle$ in terms of bulk diagrams \cite{Lysov:2022nsv}. First, we have \emph{boundary-bulk propagators} $h_1(x,u)$ and $h_2(x,u)$ with spins $s_1,s_2$, corresponding to the boundary currents $J^{(s_1)},J^{(s_2)}$. We don't require their precise expressions here. Their relevant properties are that they're source-free, i.e. their Fronsdal curvature \eqref{eq:Fronsdal} vanishes, and that they're in TT gauge, i.e. they satisfy the transversality condition \eqref{eq:h_TT} in addition to \eqref{eq:h_tensor_properties}-\eqref{eq:trace_h}. Next, we have the DV particle on the geodesic $\gamma(\ell_3,\ell_3')$ that corresponds to the boundary bilocal $\calO(\ell_3,\ell_3')$. At every spin $s_3$, this particle produces a linearized Fronsdal field $h_3(x,u)$, given by \eqref{eq:DV_h}. Out of these ingredients, the correlator is constructed as:
\begin{align}
	\langle J^{(s_1)}J^{(s_2)}\calO\rangle = -\sum_{s_3}S^{(s_1,s_2,s_3)}_{\text{ST}}[h_1,h_2,h_3] + S^{(s_1)}_{\text{min}}[h_1;\gamma]\,S^{(s_2)}_{\text{min}}[h_2;\gamma] - S^{(s_1,s_2)}_{\text{new}}[h_1,h_2;\gamma] \ . \label{eq:JJO}
\end{align}
\begin{figure}%
	\centering%
	\includegraphics[scale=0.6]{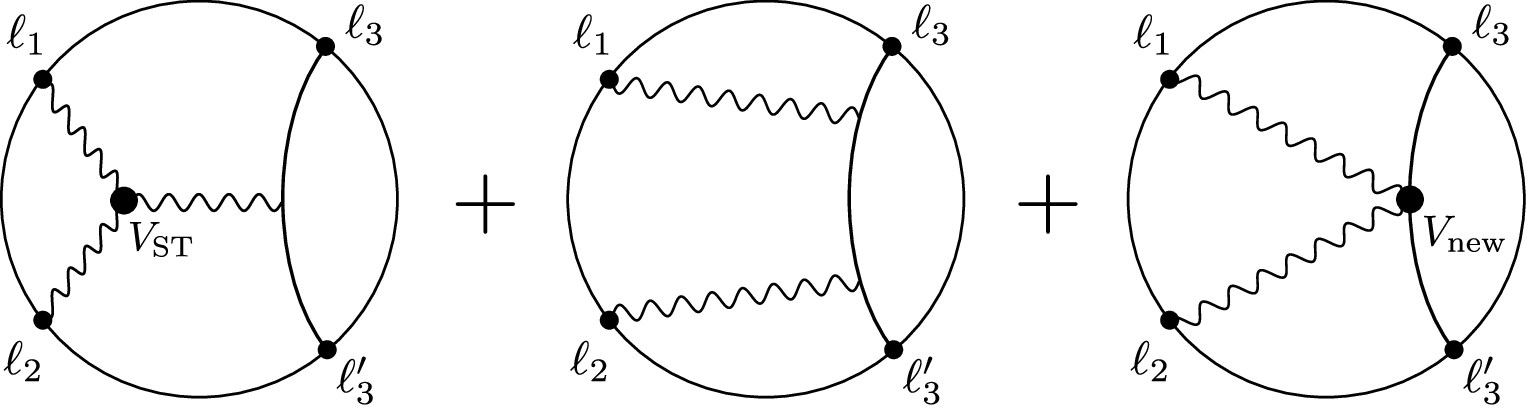} \\
	\caption{The bulk diagrams that describe the correlator $\big\langle J^{(s_1)}(\ell_1)J^{(s_2)}(\ell_2)\calO(\ell_3,\ell_3')\big\rangle$ of two local boundary currents and one bilocal. $V_{\text{ST}}$ is the Sleight-Taronna cubic vertex, while $V_{\text{new}}$ is the new vertex we are looking for.}
	\label{fig:jjO} 
\end{figure}%
Each term in \eqref{eq:JJO} describes a different bulk diagram, depicted in figure \ref{fig:jjO}. The first term is the Sleight-Taronna cubic vertex \eqref{eq:S_cubic}-\eqref{eq:V_ST}. The second term is a product of two minimal couplings \eqref{eq:S_min}. The third term contains our missing vertex $V_{\text{new}}^{(s_1,s_2)}$. The corresponding action can be parameterized as:
\begin{align}
	S^{(s_1,s_2)}_{\text{new}}[h_1,h_2;\gamma] = -\int_\gamma d\tau\,V^{(s_1,s_2)}_{\text{new}}\big(\del_{x_1},\del_{u_1};\del_{x_2},\del_{u_2};t(\tau)\big) h_1(x_1,u_1)h_2(x_2,u_2)\Big|_{x_1=x_2=x(\tau)} \ , \label{eq:S_new}
\end{align}
where we recall that $t^\mu(\tau)$ is the unit tangent \eqref{eq:t_0} to the DV worldline. Our goal is to find an explicit expression for the operator $V^{(s_1,s_2)}_{\text{new}}$ in \eqref{eq:S_new}.

\section{Gauge variation of $V_{\text{ST}}$ and guess for $V_{\text{new}}$} \label{sec:gauge}

\subsection{Setup}

We now set out to find the new vertex \eqref{eq:S_new}, using the overall gauge invariance of the correlator \eqref{eq:JJO}. Thus, we replace one of the external fields in \eqref{eq:JJO}, e.g. $h_2(x,u)$, by a gauge variation \eqref{eq:gauge_transformation}, compute the resulting variation of the $\sum_{s_3}S^{(s_1,s_2,s_3)}_{\text{ST}}$ term, and seek a compensating expression $S^{(s_1,s_2)}_{\text{comp}}$ of the form \eqref{eq:S_new} whose variation would cancel the latter:
\begin{align}
	S^{(s_1,s_2)}_{\text{comp}}[h_1,h_2;\gamma] &= -\int_\gamma d\tau\,V^{(s_1,s_2)}_{\text{comp}}\big(\del_{x_1},\del_{u_1};\del_{x_2},\del_{u_2};t(\tau)\big) h_1(x_1,u_1)h_2(x_2,u_2)\Big|_{x_1=x_2=x(\tau)} \ ; \label{eq:S_comp} \\
	\delta S^{(s_1,s_2)}_{\text{comp}} &= -\sum_{s_3}\delta S^{(s_1,s_2,s_3)}_{\text{ST}} \label{eq:delta_S_comp} \ .
\end{align}
 This should then equal the desired $S^{(s_1,s_2)}_{\text{new}}$, up to gauge-invariant pieces. In fact, the remaining $S^{(s_1)}_{\text{min}}S^{(s_2)}_{\text{min}}$ term in \eqref{eq:JJO} is an example of such a gauge-invariant piece. Our precise conjecture, verified for $s_1=s_2=0$ in the following sections, is that the simplest expression $S^{(s_1,s_2)}_{\text{comp}}$ that cancels the gauge variation is actually the \emph{sum} of the $S^{(s_1)}_{\text{min}}S^{(s_2)}_{\text{min}}$ term and the correct $S^{(s_1,s_2)}_{\text{new}}$:
 \begin{align}
 	S^{(s_1,s_2)}_{\text{comp}} = S^{(s_1,s_2)}_{\text{new}} - S^{(s_1)}_{\text{min}}S^{(s_2)}_{\text{min}} \ . \label{eq:guess}
 \end{align}
 Note that, in the terminology of \cite{Lysov:2022nsv}, the $S^{(s_1)}_{\text{min}}S^{(s_2)}_{\text{min}}$ piece is non-local along the worldline's ``time'' direction. As we will see in sections \ref{sec:locality}-\ref{sec:test}, this is in fact too harsh: due to the spacetime's curvature, our compensating vertex $V^{(s_1,s_2)}_{\text{comp}}$ will manage to reach infinite coordinate time $\tau\to\pm\infty$ through a finite affine shift ($O(1)$ in units of the AdS radius) in a complex null direction. Thus, in this paper, we consider both terms in \eqref{eq:guess} as sufficiently local.
 
Our gauge-variation computation is set up entirely in bulk terms: we don't use the value of the holographic correlator, and we consider $h_1,h_2$ as just some source-free fields in TT gauge, rather than boundary-bulk propagators specifically. 
In this setup, the existence of an appropriate $S^{(s_1,s_2)}_{\text{comp}}$ with no inverse derivatives (which is predicted by the holographic arguments in \cite{Lysov:2022nsv}) will arise from ``magical'' cancellations among the tower of spins $s_3$. 

Let us now set up the calculation. Our first ingredient is the field $h_1(x_1,u_1)$. In addition to its tensor properties \eqref{eq:h_tensor_properties}-\eqref{eq:trace_h}, we assume the transverse and source-free constraints:
\begin{align}
	(\del_{u_1}\cdot\del_{x_1})h_1 &= 0 \ ; \label{eq:div_h1} \\
	(\del_{x_1}\cdot\del_{x_1})h_1 &= 0 \ . \label{eq:Box_h1}
\end{align}
Next, we have the gauge parameter $\Lambda_2(x_2,u_2)$. In addition to its tensor properties \eqref{eq:Lambda_tensor_properties}, it satisfies the constraints \eqref{eq:div_Lambda},\eqref{eq:Lambda_TT} that preserve TT gauge:
\begin{align}
	(\del_{u_2}\cdot\del_{x_2})\Lambda_2 &= 0 \ ; \\
	(\del_{x_2}\cdot\del_{x_2})\Lambda_2 &= -\frac{2(2s_2-1)}{x_2\cdot x_2}\,\Lambda_2 \ . \label{eq:Box_Lambda2}
\end{align}
Finally, we have the DV particle's field $h_3(x_3,u_3)$ at every spin $s_3$. This is neither transverse nor source-free. Introducing a notation for the divergence, and recalling the formula \eqref{eq:Fronsdal} for the Fronsdal curvature, we have:
\begin{align}
	(\del_{u_3}\cdot\del_{x_3})h_3 &\equiv D_3 \ ; \\
	(\del_{x_3}\cdot\del_{x_3})h_3 &= -F_3 + \left(u_3\cdot\del_{x_3} + (2s_3-1)\frac{u_3\cdot x_3}{x_3\cdot x_3} \right)D_3 \ . \label{eq:Box_h3}
\end{align}
We will not need the explicit expressions for the potentials $h_3$ or their divergences $D_3$. However, we'll eventually use the expression \eqref{eq:DV_F} for the Fronsdal curvatures $F_3$.

\subsection{General gauge variation}

Here, we describe the calculation steps that don't use the specific form \eqref{eq:DV_F} of the Fronsdal curvatures, i.e. that are valid for generic sources. We start by writing the gauge variation of the action \eqref{eq:S_cubic} of the Sleight-Taronna vertex \eqref{eq:V_ST}-\eqref{eq:Y} w.r.t. the 2nd field, not yet summing over the 3rd field's spin:
\begin{align}
	\begin{split}
	\delta&S^{(s_1,s_2,s_3)}_{\text{ST}} = -c_{s_1,s_2,s_3}\int_{EAdS_4}d^4x\,\Big(Y_{12}^{s_1}Y_{23}^{s_2}Y_{31}^{s_3} + (-1)^{s_1+s_2+s_3}Y_{13}^{s_1}Y_{21}^{s_2}Y_{32}^{s_3}\Big) \\
	  &\times\left(u_2\cdot\del_{x_2} + (2s_2-1)\frac{u_2\cdot x_2}{x_2\cdot x_2} \right) h_1(x_1,u_1)\Lambda_2(x_2,u_2)h_3(x_3,u_3)\Big|_{x_1=x_2=x_3=x} \ .
	\end{split} \label{eq:delta_S_ST}
\end{align}
We now manipulate the integrand in \eqref{eq:delta_S_ST} using the methods of \cite{Buchbinder:2006eq,Joung:2011ww,Lysov:2022nsv}. This involves repeatedly commuting factors of $x_i^\mu,u_i^\mu,\del_{x_i}^\mu,\del_{u_i}^\mu$ against each other, invoking the fields' properties \eqref{eq:h_tensor_properties}-\eqref{eq:Lambda_tensor_properties},\eqref{eq:div_h1}-\eqref{eq:Box_h3}, invoking $x_1^\mu = x_2^\mu = x_3^\mu \equiv x^\mu$, $x\cdot x = -1$ and $u_i^\mu=0$ to the left of all derivatives (the latter encodes the fact that the integrand is a scalar), and integrating by parts while discarding boundary terms. When integrating by parts, one must keep in mind the delta function in \eqref{eq:int_4d_5d}. Its effect is that total derivatives $\del_{x_1}^\mu+\del_{x_2}^\mu+\del_{x_3}^\mu$ don't quite vanish, but can be converted into algebraic factors \cite{Joung:2011ww,Lysov:2022nsv}. 

In this way, we can rewrite the first term in \eqref{eq:delta_S_ST} as:
\begin{align}
	&Y_{12}^{s_1} Y_{23}^{s_2} Y_{31}^{s_3}\left(u_2\cdot \partial_{x_2} + (2s_2 -1)\frac{u_2 \cdot x_2}{x_2\cdot x_2} \right)h_1\Lambda_2 h_3 \label{eq:var_VL_F3_D3} \\
	&\approx \frac{s_2}{2}\,Y_{12}^{s_1} Y_{23}^{s_2-1}\Big(Y_{31}^{s_3}h_1\Lambda_2 F_3 + s_3\big[\partial_{x_1}\cdot \partial_{x_2} + (2s_1+1)(s_1+s_2+s_3-1) \big] Y_{31}^{s_3-1}h_1\Lambda_2 D_3 \Big) \ , \nonumber
\end{align}
where ``$\approx$'' means ``equal up to integration by parts''. Along the way to \eqref{eq:var_VL_F3_D3}, we used Lemma 1 from \cite{Lysov:2022nsv}:
\begin{align}
	Y_{12}^{p_1} Y_{23}^{p_2} Y_{31}^{p_3}(x_3 \cdot x_3 + 1)(\dots) \approx -2p_1 p_2 Z_{12} Y_{12}^{p_1-1} Y_{23}^{p_2} Y_{31}^{p_3-1}(\dots) \ ,
\end{align}
where ``$(\dots)$'' is any product of traceless fields in the $EAdS_4$ tangent space, and $Z_{12}$ is an index contraction between the 1st and 2nd fields:
\begin{align}
	Z_{12} \equiv \del_{u_1}\cdot\del_{u_2} \ .
\end{align}
Next, we integrate by parts to remove all $\del_{x_3}^\mu$ derivatives from the $F_3$ and $D_3$ factors in \eqref{eq:var_VL_F3_D3}. This results in:
\begin{align}
   &(-1)^{s_2-1} \!\!\!\!\sum_{k=0}^{\text{min}(s_1, s_2-1)}\!\!\!\!\frac{2^{k-1} s_1! s_2!}{(s_1-k)!(s_2-1-k)!}\,Z_{12}^k Y_{12}^{s_1-k} Y_{21}^{s_2-1-k} \label{eq:var_VL_no_del_x3} \\
   &\times\Big( Y_{31}^{s_3}h_1\Lambda_2F_3 + s_3 Y_{31}^{s_3-1} \big[\partial_{x_1} \cdot \partial_{x_2} + (2s_1+2s_2-2k-1)(s_1+s_2+s_3-k-1)\big]h_1\Lambda_2D_3\Big) \ . \nonumber
\end{align}
Analogously, the second term in \eqref{eq:delta_S_ST} becomes:
\begin{align}
	&(-1)^{s_2+s_3-1} \!\!\!\!\sum_{k=0}^{\text{min}(s_1, s_2-1)}\!\!\!\!\frac{2^{k-1} s_1! s_2!}{(s_1-k)!(s_2-1-k)!}\,Z_{12}^k Y_{12}^{s_1-k} Y_{21}^{s_2-1-k} \label{eq:var_VR_no_del_x3} \\
	&\times\Big( Y_{32}^{s_3}h_1\Lambda_2 F_3 + s_3 Y_{32}^{s_3-1} \big[\partial_{x_1} \cdot \partial_{x_2} + (2s_1+2s_2-2k-1)(s_1+s_2+s_3-k-1)\big]h_1\Lambda_2 D_3 \Big) \ . \nonumber
\end{align}
Let us now add the pieces \eqref{eq:var_VL_no_del_x3}-\eqref{eq:var_VR_no_del_x3} back together. The $D_3$ terms in \eqref{eq:var_VL_no_del_x3} and \eqref{eq:var_VR_no_del_x3} are nearly identical. The only distinct factors are $Y_{31}^{s_3-1}$ vs. $(-1)^{s_3}Y_{32}^{s_3-1}$, which we combine as:
\begin{align}
	Y_{31}^{s_3-1} + (-1)^{s_3}Y_{32}^{s_3-1} = (Y_{31} +Y_{32})\sum_{r=0}^{s_3-2} (-1)^r Y_{31}^{s_3-2-r} Y_{32}^r \ .
\end{align}
The factor of $Y_{31} +Y_{32}$ is then integrated by parts into a divergence $\del_{u_3}\cdot\del_{x_3}$, which turns $D_3$ into the trace $F'_3\equiv (\del_{u_3}\cdot\del_{u_3})F_3$ of the Fronsdal curvature via \eqref{eq:trace_F}:
\begin{align}
	(Y_{31} +Y_{32})D_3 \approx -(\del_{u_3}\cdot\del_{x_3})D_3 = -\frac{1}{2}F'_3 \ .
\end{align}
We thus end up with the gauge variation \eqref{eq:delta_S_ST} expressed entirely in terms of $F_3$ and its trace $F'_3$ (as expected, since for \emph{source-free} traceless fields, $S_{\text{ST}}^{(s_1,s_2,s_3)}$ is gauge-invariant \cite{Lysov:2022nsv}):
\begin{align}
	&\delta S^{(s_1,s_2,s_3)}_{\text{ST}} =  (-1)^{s_2} c_{s_1,s_2,s_3}\int_{EAdS_4}d^4x\!\!\!\!\sum_{k=0}^{\text{min}(s_1, s_2-1)}\!\!\!\!\frac{2^{k-1} s_1! s_2!}{(s_1-k)!(s_2-1-k)!}\,Z_{12}^k Y_{12}^{s_1-k} Y_{21}^{s_2-1-k} \nonumber \\
	&\times\bigg( Y_{31}^{s_3} \,h_1\Lambda_2 F_3 \nonumber \\
	&\quad + (-1)^{s_3}Y_{32}^{s_3}\,h_1\Lambda_2 F_3 \label{eq:delta_S_F} \\
	&\quad -\frac{s_3}{2}\big[\partial_{x_1} \cdot \partial_{x_2} + (2s_1+2s_2-2k-1)(s_1+s_2+s_3-k-1)\big]\sum_{r=0}^{s_3-2} (-1)^r Y_{31}^{s_3-2-r} Y_{32}^r\,h_1\Lambda_2 F'_3 \bigg) \ . \nonumber
\end{align}
Here, the second line is the $F_3$ term from \eqref{eq:var_VL_no_del_x3}, the third line is the $F_3$ term from \eqref{eq:var_VR_no_del_x3}, and the fourth line comes from the $D_3$ terms in \eqref{eq:var_VL_no_del_x3}-\eqref{eq:var_VR_no_del_x3}. 

\subsection{Plugging in the DV Fronsdal curvatures and summing over spin}

We now invoke the expression \eqref{eq:DV_F} for the Fronsdal curvatures $F_3$:
\begin{align}
	F_3(x,u_3) &= Q_{(s_3)}\,\delta^3_\gamma(x)\left(\calT^{(s_3)}(x,u_3) - \frac{1}{4}\,g_{\mu\nu}u_3^\mu u_3^\nu\times\left\{
	\begin{array}{cl}
		0 & \quad s_3<2 \\
		\frac{1}{s_3(s_3-1)}\,\calT^{(s_3-2)}(x,u_3) & \quad s_3\geq 2
	\end{array} \right.
	\right) \ , \label{eq:DV_F_again}
\end{align}
whose trace is given by the second term as:
\begin{align}
	F'_3(x,u_3) &= -Q_{(s_3)}\,\delta^3_\gamma(x)\times\left\{
	\begin{array}{cl}
		0 & \quad s_3<2 \\
		\frac{1}{s_3-1}\,\calT^{(s_3-2)}(x,u_3) & \quad s_3\geq 2
	\end{array} \right. \ .
\end{align}
Note that we no longer need separate bulk coordinates $x_3^\mu$ in the argument of $F_3,F'_3$, since there are no $\del^\mu_{x_3}$ derivatives in our gauge variation \eqref{eq:delta_S_F}. 

Next, we plug in the DV charges \eqref{eq:Q} and Sleight-Taronna coupling constants \eqref{eq:c}, and sum \eqref{eq:delta_S_F} over the spin $s_3$. Some progress can be made using just the (traceless + trace) structure of \eqref{eq:DV_F_again}, without invoking the detailed expression for the traceless tensors $\calT^{(p)}(x,u_3)$. Specifically, when we plug \eqref{eq:DV_F_again} into the second line of \eqref{eq:delta_S_F}, the $Y_{31}$ operator contracts the indices of the metric $g_{\mu\nu}$ in \eqref{eq:DV_F_again} with $\del_{x_1}^\mu$ derivatives. The result can be evaluated using the field equation \eqref{eq:Box_h1}. Then, performing the sum over spins $s_3$, we find that the first (traceless) term in \eqref{eq:DV_F_again} for each $s_3$ cancels against the second (trace) term for $s_3+2$. Thus, when summed over spins, the second line of \eqref{eq:delta_S_F} vanishes. 

A similar analysis applies to the third line of \eqref{eq:delta_S_F}. However, in place of the field equation \eqref{eq:Box_h1}, we now encounter the slightly more complicated TT-gauge condition \eqref{eq:Box_Lambda2}. As a result, after cancelling the traceless term of \eqref{eq:DV_F_again} for $s_3$ with the trace term for $s_3+2$, the trace term survives with a coefficient proportional to the RHS of \eqref{eq:Box_Lambda2}. All in all, the sum over $s_3$ of the variation \eqref{eq:delta_S_F} consists now entirely of traced Fronsdal curvatures $F'_3 \sim \calT^{(s_3-2)}$ on the DV worldline:
\begin{align}
	&\sum_{s_3}\delta S^{(s_1,s_2,s_3)}_{\text{ST}} = \frac{4}{N}(-1)^{s_2}\sum_{s_3=2}^\infty\frac{(i\sqrt{2})^{s_1+s_2+2s_3}}{\Gamma(s_1+s_2+s_3)}\int_\gamma d\tau \nonumber \\
	&\times\!\!\sum_{k=0}^{\text{min}(s_1, s_2-1)}\!\!\!\! \frac{2^k s_1! s_2!}{(s_1-k)!(s_2-1-k)!}\,Z_{12}^k Y_{12}^{s_1-k} Y_{21}^{s_2-1-k} \nonumber \\
	&\times \bigg((-1)^{s_3}(2s_2-1)(s_3-2)!\binom{s_1+s_2+s_3-1}{k}Y_{32}^{s_2}\frac{1}{x_2\cdot x_2} \label{eq:delta_S_T} \\
	&\qquad +\frac{s_3}{s_3-1}\big[\partial_{x_1} \cdot \partial_{x_2} + (2s_1+2s_2-2k-1)(s_1+s_2+s_3-k-1)\big]\sum_{r=0}^{s_3-2} (-1)^r Y_{31}^{s_3-2-r} Y_{32}^r\bigg) \nonumber \\
	&\times h_1(x_1,u_1)\Lambda_2(x_2,u_2)\calT^{(s_3-2)}(x,u_3)\Big|_{x_1=x_2=x(\tau)} \ . \nonumber
\end{align}
Now comes the most intense step. We plug in the explicit expression \eqref{eq:T} for $\calT^{(s_3-2)}(x,u_3)$:
\begin{align}
	\calT^{(s_3-2)}(x,u_3) = \frac{1}{(s_3-2)!}\sum_{n=0}^{\lfloor (s_3-2)/2 \rfloor} \binom{s_3-2-n}{n}\left(-\frac{1}{4}g_{\mu\nu}(x)u_3^\mu u_3^\nu \right)^n (t\cdot u_3)^{s_3-2-2n} \ . \label{eq:T_again}
\end{align}
We then evaluate the third line of \eqref{eq:delta_S_T}. Here, the $Y_{32}$ factors again contract the $g_{\mu\nu}$ factors from \eqref{eq:T_again} with $\del_{x_2}^\mu$ derivatives, and these contractions can be evaluated using \eqref{eq:Box_Lambda2}. A piece of the result combines with the fourth line of \eqref{eq:delta_S_T}, and arranges back into a gradient \eqref{eq:gauge_transformation} of the gauge parameter $\Lambda_2$:
\begin{align}
&\sum_{s_3}\delta S^{(s_1,s_2,s_3)}_{\text{ST}} = -\frac{8}{N}(-1)^{s_2}\sum_{s_3=2}^\infty\frac{(i\sqrt{2})^{s_1+s_2+2s_3}s_3!}{(s_3-1)^2\Gamma(s_1+s_2+s_3)}\int_\gamma d\tau \nonumber \\
&\qquad \times\!\!\sum_{k=0}^{\text{min}(s_1, s_2)}\!\!\!\! \frac{2^k s_1! s_2!}{(s_1-k)!(s_2-k)!}\,Z_{12}^k Y_{12}^{s_1-k} Y_{21}^{s_2-k} \sum_{r=0}^{s_3-2} (-1)^r Y_{31}^{s_3-2-r} Y_{32}^r \label{eq:delta_S_final} \\
&\qquad \times \left(u_2\cdot\del_{x_2} + (2s_2-1)\frac{u_2\cdot x_2}{x_2\cdot x_2} \right)h_1(x_1,u_1)\Lambda_2(x_2,u_2)\calT^{(s_3-2)}(x,u_3)\bigg|_{x_1=x_2=x(\tau)} \ . \nonumber
\end{align}
The remaining piece from the third line of \eqref{eq:delta_S_T} vanishes, thanks to a miraculous cancellation from the sum over $s_3$. Specifically, by rearranging the summation labels $(s_3,n)$ into $(j\equiv s_3-2-2n,n)$, the remaining piece becomes proportional to the vanishing infinite sum:
\begin{align}
	\sum_{n=0}^\infty (-1)^n (j+2n+1)\frac{(j+n)!}{n!} = 0 \ .
\end{align}

\subsection{The compensating vertex}

Let us return to the main result \eqref{eq:delta_S_final}. Thanks to the gradient on $\Lambda_2$, it is of the desired form \eqref{eq:S_comp}-\eqref{eq:delta_S_comp}, i.e. it can be cancelled by a compensating vertex of the form:
\begin{align}
	\begin{split}
	V^{(s_1,s_2)}_{\text{comp}} ={}& -\frac{8}{N}(-1)^{s_2}\sum_{s_3=2}^\infty\frac{(i\sqrt{2})^{s_1+s_2+2s_3}s_3!}{(s_3-1)^2\Gamma(s_1+s_2+s_3)} \sum_{k=0}^{\text{min}(s_1, s_2)}\!\!\!\!\frac{2^k s_1! s_2!}{(s_1-k)!(s_2-k)!} \\
	&\times Z_{12}^k Y_{12}^{s_1-k} Y_{21}^{s_2-k} \sum_{r=0}^{s_3-2} (-1)^r Y_{31}^{s_3-2-r} Y_{32}^r\,\calT^{(s_3-2)}(x,u_3) \ . 
	\end{split} \label{eq:V_comp}
\end{align}
Let us recall the meanings of the operators that enter this expression:
\begin{itemize}
	\item $Z_{12}$ is an index contraction between the two fields that enter the vertex.
	\item $Y_{12}$ and $Y_{21}$ contract an index on one of the fields with a spacetime derivative acting on the other.
	\item $Y_{31}$ and $Y_{32}$ contract a spacetime derivative acting on one of the two fields with an index from the traceless tensor $\calT^{(s_3-2)}$, associated with the worldline.
\end{itemize}
Note that, although the 1st and 2nd fields played different roles in our gauge-variation calculation, the $1\leftrightarrow 2$ symmetry is now completely restored, apart from the sign factor $(-1)^{s_2}$. In particular, we can now include the case $s_2=0$, even though it has no gauge variation.

The many nested sums that enter \eqref{eq:V_comp} can be packaged into a compact expression. First, the worldline's traceless tensors $\calT^{(s_3-2)}$ can be packaged into:
\begin{align}
	\sum_{p=0}^\infty (-2)^p\,p!\,\calT^{(p)}(x,u_3) = \frac{1}{1 + 2(t\cdot u_3) + g_{\mu\nu}u_3^\mu u_3^\nu} = \frac{1}{g_{\mu\nu}u^\mu_0 u^\nu_0} \ , \label{eq:T_packaged}
\end{align}
where we shifted the auxiliary variable $u_3^\mu$ as:
\begin{align}
	u_0^\mu \equiv t^\mu + u_3^\mu \ .
\end{align}
Next, we introduce the Bessel-Clifford function $\calC_0(z)$, related to the more familiar Bessel function $J_0$ via $J_0(z) = \calC_0(-z^2/2)$:
\begin{align}
	\calC_0(z) = \sum_{m=0}^\infty\frac{z^m}{(m!)^2} \ .
\end{align}
In terms of these objects, the compensating vertex \eqref{eq:V_comp} can be packaged neatly as:
\begin{align}
	    &V^{(s_1,s_2)}_{\text{comp}} = -\frac{16}{N}(-1)^{s_2}(i\sqrt{2})^{s_1 + s_2}s_1! s_2!\,(u_0\cdot \partial_{u_0}) \label{eq:V_comp_packaged} \\
	    &\quad \times \frac{\mathcal{C}_0 (2Z_{12} +Y_{12} + Y_{21} + Y_{01}) - \mathcal{C}_0 (2Z_{12} +Y_{12} + Y_{21} - Y_{02})}{Y_{01} + Y_{02}}\left.\frac{1}{g_{\mu \nu}u_0^\mu u_0^\nu}\right|_{u_0=t} \ . \nonumber
\end{align}
Note that the differential operator $Y_{01}+Y_{02}$ in the denominator is just an artefact of the compact expression: in the original sum \eqref{eq:V_comp}, all derivatives enter with non-negative powers. Despite this, since the series in derivatives is infinite, the locality of \eqref{eq:V_comp},\eqref{eq:V_comp_packaged} is not a-priori obvious. In the next section, we will make this locality structure explicit in the simplest case $s_1=s_2=0$. Other finite values of $s_1,s_2$ should be qualitatively similar, since they only modify the tower of derivatives via the powers of $Z_{12},Y_{12},Y_{21}$ in \eqref{eq:V_comp_packaged}, which are bounded from above by $s_1,s_2$.

\section{Structure of non-locality for $s_1=s_2=0$} \label{sec:locality}

For scalar fields $s_1=s_2=0$, the compensating vertex \eqref{eq:V_comp},\eqref{eq:V_comp_packaged} reduces to:
\begin{align}
	\begin{split}
  	  V^{(0,0)}_{\text{comp}} &= -\frac{16}{N}(u\cdot \partial_u)\frac{\mathcal{C}_0 (\del_u\cdot\del_{x_1}) - \mathcal{C}_0 (-\del_u\cdot\del_{x_2})}{\del_u\cdot(\del_{x_1} + \del_{x_2})}\left.\frac{1}{g_{\mu \nu}u^\mu u^\nu}\right|_{u=t} \\
	    &= \frac{16}{N} \sum_{s=2}^\infty \frac{s}{((s-1)!)^2} \sum_{r=0}^{s-2} (-1)^r (\del_u\cdot\del_{x_1})^{s-2-r} (\del_u\cdot\del_{x_2})^r \left.\frac{1}{g_{\mu \nu}u^\mu u^\nu}\right|_{u=t} \ .
	\end{split} \label{eq:V_comp_00}
\end{align}
Here, the summation label $s$ corresponds to the exchanged spin $s_3$ in \eqref{eq:delta_S_final}, which propagated into the vertex \eqref{eq:V_comp}. We now invoke the trick \eqref{eq:T_average}, which turns the traceless tensors $\calT^{(s)}$ inside $1/(g_{\mu \nu}u^\mu u^\nu)$ (c.f. \eqref{eq:T_packaged}) into averaged powers of a complex null vector $k^\mu$. This brings \eqref{eq:V_comp_00} into the form:
\begin{align}
	V^{(0,0)}_{\text{comp}} = \frac{16}{N} \sum_{s=2}^\infty \frac{s}{(s-1)!} \sum_{r=0}^{s-2} (-1)^r \big\langle (k\cdot \partial_{x_1})^r (k\cdot \partial_{x_2})^{s-2-r}  \big\rangle \ . \label{eq:V_comp_average}
\end{align}
Here, as in \eqref{eq:T_average}, we define $k^\mu \equiv t^\mu + in^\mu$, and $\langle\dots\rangle$ denotes averaging the unit vector $n^\mu$ over the 2-sphere of $EAdS_4$ directions orthogonal to $t^\mu$. 

We recognize the tower of derivatives in \eqref{eq:V_comp_average} as a close relative of the finite shift $e^{k\cdot\del_x} = \sum_{n=0}^\infty(k\cdot\del_x)^n/n!$. More precisely, the tower can be expressed as the sum of a finite shift and an integral: 
\begin{align}
	&V^{(0,0)}_{\text{comp}} = V^{(0,0)}_{\text{shift}} + V^{(0,0)}_{\text{new}} \ ; \label{eq:V_comp_sum} \\
	&V^{(0,0)}_{\text{shift}}\,h_1(x_1)h_2(x_2)\Big|_{x_1=x_2=x} = \frac{16}{N}\,\big\langle h_1(x)h_2(x+k) + h_1(x-k)h_2(x) \big\rangle \ ; \label{eq:V_shift} \\
	\begin{split}
	    &V^{(0,0)}_{\text{new}}\,h_1(x_1)h_2(x_2)\Big|_{x_1=x_2=x} = \frac{16}{N}\int_0^1 a\,da\,\Big\langle h_1\big(x-ak\big)h'_2\big(x+(1-a)k\big) \\
	    &\qquad\qquad\qquad\qquad\qquad\qquad\qquad\qquad\qquad - h'_1\big(x-(1-a)k\big)h_2\big(x+ak\big) \Big\rangle \ , \label{eq:V_new}
	\end{split}
\end{align}
where $(\dots)'$ is the derivative $k\cdot\del_x$. As we will justify in the next section, the integral piece \eqref{eq:V_new} is indeed our sought-after new vertex $V^{(0,0)}_{\text{new}}$, while the shift piece \eqref{eq:V_shift} corresponds to the $S^{(0)}_{\text{min}}S^{(0)}_{\text{min}}$ diagram in \eqref{eq:JJO}:
\begin{align}
	\int_\gamma d\tau\,V^{(0,0)}_{\text{shift}}\,h_1(x_1)h_2(x_2)\Big|_{x_1=x_2=x(\tau)} = S^{(0)}_{\text{min}}[h_1;\gamma]S^{(0)}_{\text{min}}[h_2;\gamma] \ . \label{eq:shift_min_min}
\end{align}
The locality structure of \eqref{eq:V_comp_sum}-\eqref{eq:V_new} is now manifest: the vertex involves fields that are (complex-)null-separated from the worldline point $x$ by an affine parameter $-1\leq a\leq1$ in units of the AdS radius. This is in agreement with the original expectations for the non-locality scale of HS Gravity. 

In fact, our integral formula \eqref{eq:V_new} for $V^{(0,0)}_{\text{new}}$ bears a striking resemblance to a formula obtained in \cite{Lysov:2022nsv} (section 5B) for the diagram $\sum_{s>0} S_{\text{ST}}^{(0,0,s)}$, where the sum over spins also resulted in a finite shift along $k^\mu$. To make this correspondence explicit, we recall the $EAdS_4$ coordinate system from \cite{Lysov:2022nsv} adapted to the DV worldline, whose endpoints we set at $\ell^\mu = (\frac{1}{2},\frac{1}{2},\vec 0)$ and $\ell'^\mu = (\frac{1}{2},-\frac{1}{2},\vec 0)$:
\begin{align}
	x^\mu(\tau,R,\theta,\phi) = \left(\sqrt{1+R^2}\,\cosh\tau,\sqrt{1+R^2}\,\sinh\tau,R\cos\theta,R\sin\theta\cos\phi,R\sin\theta\sin\phi \right) \ . \label{eq:x_cylindric}
\end{align}
Here, $R$ is the radial distance function \eqref{eq:R}, $\tau$ is an extension of the worldline proper ``time'' into $R>0$, and the angles $(\theta,\phi)$ parameterize the 2-sphere of directions around the worldline.
Consider now the structure of $S_{\text{new}}^{(0,0)}$ and $\sum_{s>0} S_{\text{ST}}^{(0,0,s)}$ in terms of these coordinates. In $S_{\text{ST}}^{(0,0,s)}$, we have an integral with measure $d^4x = R^2 dR\,d\tau d^2\Omega$ over the position of the Sleight-Taronna vertex. Out of these, the ``time'' integral $d\tau$ can be identified with the worldline integral in \eqref{eq:S_new}; the angular integral $d^2\Omega = \sin\theta d\theta d\phi$ can be identified with the 2-sphere averaging in \eqref{eq:V_new}; finally, the radial integral $R^2 dR$ integral absorbs the factor of $1/R$ from the DV potentials \eqref{eq:DV_h} to become $R dR$, and can then be identified with the $ada$ integral in \eqref{eq:V_new}, up to a factor of $i$ between the two integration parameters. All in all, the two actions can be written as:
\begin{align}
	&-\sum_{s>0} S_{\text{ST}}^{(0,0,s)} =  \frac{32}{N}\int_{-\infty}^\infty d\tau \int_0^\infty RdR\,\big\langle h_1(x)h'_2(x+k) - h'_1(x-k)h_2(x)\big\rangle \ ; \label{eq:S_ST} \\
	&-S^{(0,0)}_{\text{new}} = \frac{16}{N}\int_{-\infty}^\infty d\tau \left(\int_{-i}^0 RdR\,\big\langle h_1(x)h'_2(x+k)\big\rangle - \int_i^0 RdR\,\big\langle h'_1(x-k)h_2(x)\big\rangle \right) \ . \label{eq:S_new_contour}
\end{align}
We see that the two terms in \eqref{eq:S_new_contour} are the same as in \eqref{eq:S_ST}, but integrated over imaginary radial intervals $R\in(\pm i,0)$ instead of the standard $R\in(0,\infty)$, and with an overall factor of $1/2$. Note that the notations in \eqref{eq:S_ST}-\eqref{eq:S_new_contour} work slightly differently from \eqref{eq:V_new}: in \eqref{eq:S_ST}-\eqref{eq:S_new_contour}, the bulk point $x$ is a function of the integration variables, while in \eqref{eq:V_new}, it is fixed on the worldline.

We thus see that the three diagrams in \eqref{eq:JJO} are not as distinct as they may appear. First, both the $S^{(0,0)}_{\text{new}}$ and $S^{(0)}_{\text{min}}S^{(0)}_{\text{min}}$ diagrams arise from the simplest compensating expression $S^{(0,0)}_{\text{comp}}$ for the gauge variation of $\sum_s S^{(s_1,s_2,s)}_{\text{ST}}$, analytically continued to $s_1=s_2=0$. Second, the $S^{(0,0)}_{\text{new}}$ diagram is essentially just a contour deformation of $\sum_{s>0} S_{\text{ST}}^{(0,0,s)}$.

\section{Holographic test for $s_1=s_2=0$} \label{sec:test}

So far, we haven't yet demonstrated that \eqref{eq:V_new} is the correct missing vertex $V_{\text{new}}^{(0,0)}$, or that the shift term \eqref{eq:V_shift} reproduces the $S^{(0)}_{\text{min}}S^{(0)}_{\text{min}}$ diagram as in \eqref{eq:shift_min_min}. That is the task of the present section. We continue to closely follow the holographic setup from section 5 of \cite{Lysov:2022nsv}. In the coordinates \eqref{eq:x_cylindric}, we parameterize the on-shell modes of the scalar fields $h(x)$ in terms of frequencies $\omega$ w.r.t. the ``time'' $\tau$, and angular momentum numbers $(l,m)$ w.r.t. the 2-sphere $(\theta,\phi)$. By $SO(3)$ symmetry, it's sufficient to consider the $m=0$ modes. The explicit mode functions read:
\begin{align}
	h_{\omega,l}(\tau,R,\theta) &= e^{i\omega\tau} P_l(\cos\theta)\,\psi_{\omega,l}(R) \ ; \\ 
	\psi_{\omega,l}(R) &= \frac{1}{\sqrt{R\sqrt{1+R^2}}}\,P_{-\frac{1}{2}+i\omega}^{-\frac{1}{2}-l}\!\left(\frac{1}{\sqrt{1+R^2}}\right) \ , \label{eq:modes}
\end{align}
where $P_l^m$ are the associated Legendre functions. At the lowest spherical harmonic $l=0$, \eqref{eq:modes} can be written more explicitly as:
\begin{align}
	\psi_{\omega,0}(R) = \sqrt{\frac{2}{\pi}}\,\frac{\sinh(\omega\arctan R)}{\omega R} \ .
\end{align}
We now construct the holographic correlator \eqref{eq:JJO} between $h_1 = h_{\omega,l}$ and its conjugate mode $h_2 = h_{-\omega,l}$, symmetrized over the field labels $1\leftrightarrow 2$. This symmetrization causes the odd-spin terms in all the sums to cancel, so we are effectively in the minimal theory. All elements of the correlator contain a divergent $\int_{-\infty}^\infty d\tau$ integral, which we omit. We also omit the common factor $16/N$. The correlator from the CFT side reads \cite{Lysov:2022nsv}:
\begin{align}
	\big\langle J^{(0)}J^{(0)}\calO\big\rangle = \left(P_{-\frac{1}{2}+i\omega}^{\frac{1}{2}-l}(0)\right)^2 \Re\frac{1}{(\omega-i\varepsilon)(\omega+i) + l(l+1)} \ , \label{eq:CFT}
\end{align}
where the $i\varepsilon$ prescription in the denominator defines the singular behavior near $\omega=0$. At $l>0$, there is no singularity, and the $i\varepsilon$ can be dropped. At $l=0$, we can write more explicitly:
\begin{align}
	\big\langle J^{(0)}J^{(0)}\calO\big\rangle = 2\left(\delta(\omega) + \frac{\cosh^2(\pi\omega/2)}{\pi(\omega^2+1)} \right) \ .
\end{align}
Here, the $2\delta(\omega)$ term is captured by the $S^{(0)}_{\text{min}}S^{(0)}_{\text{min}}$ diagram in \eqref{eq:JJO}. That diagram (and with it the $N$-dependence of the charges \eqref{eq:Q}) was introduced in \cite{Lysov:2022nsv} for this purpose, with the idea that it converts a $\tau$-nonlocal piece of the correlator into a product of two local interactions. However, it turns out that the same $2\delta(\omega)$ is reproduced by the sufficiently-local vertex piece \eqref{eq:V_shift} from the previous section. Indeed, we find that the mode functions $h_{\omega,0}(x^\mu \pm ak^\mu)$ become ill-defined for $x$ on the worldline and $a\to 1$; a straightforward regularization $a=1-\varepsilon$ then produces the $2\delta(\omega)$. The reason why a seemingly nonlocal piece in the ``time'' direction can be reproduced by a finite shift \eqref{eq:V_shift} is that the $\tau$ coordinate actually diverges for $x^\mu \pm ak^\mu$ with $x^\mu$ on the worldline and $a\to 1$:
\begin{align}
	x^\mu\to x^\mu + ak^\mu \ : \quad (\tau,R)=(\tau,0)\to (\tau + \operatorname{arctanh}a,ia) \ .
\end{align}
The analogue of this in Lorentzian de Sitter is that the static-patch time $\tau$ diverges on the cosmological horizons, even though their affine lightlike separation from the observer is finite.

Finally, we come to verify that \eqref{eq:V_new} is the correct new vertex. To do this, we sum up the bulk diagrams, and compare to the boundary correlator \eqref{eq:CFT} (discarding the $\sim\delta(\omega)$ piece, which has already been matched). The only piece we haven't introduced yet is the contribution $S_{\text{ST}}^{(0,0,0)}$ of the scalar-cubed vertex (which, as mentioned in section \ref{sec:known:ST}, requires special treatment):
\begin{align}
	-S_{\text{ST}}^{(0,0,0)} = \left(P_{-\frac{1}{2}+i\omega}^{-\frac{1}{2}-l}(0)\right)^2 \ .
\end{align}
For $l=0$, this becomes:
\begin{align}
	-S_{\text{ST}}^{(0,0,0)}  = \frac{2\sinh^2(\pi\omega/2)}{\pi \omega} \ .
\end{align}
We now compare the CFT correlator $\big\langle J^{(0)}J^{(0)}\calO\big\rangle$ to the bulk diagrams $-\big(S_{\text{ST}}^{(0,0,0)}+\sum_{s>0} S_{\text{ST}}^{(0,0,s)}+S_{\text{new}}^{(0,0)}\big)$. For the $\sum_{s>0} S_{\text{ST}}^{(0,0,s)}$ and $S_{\text{new}}^{(0,0)}$ terms, we used Mathematica to numerically evaluate the 1-dimensional radial integrals in \eqref{eq:S_ST}-\eqref{eq:S_new_contour} for various values of $\omega$ and $l$. We find that the CFT correlator is perfectly matched by the bulk diagrams, i.e. that our new vertex \eqref{eq:V_new} is the correct missing piece of the correlator.

We also performed the check analytically for $l=0$ and general $\omega$. For this, we rearrange the first terms $\sim\left(2\int_0^\infty + \int_{-i}^0\right)dR$ from \eqref{eq:S_ST}-\eqref{eq:S_new_contour} into a contour of the form $\sim\left( \int_0^\infty + \int_{-i}^{-i+\infty}\right)dR$, then shift the integration variable to combine these into a single $\int_0^\infty$, and similarly for the second terms in \eqref{eq:S_ST}-\eqref{eq:S_new_contour}. The integral can then be performed analytically (credit to ChatGPT), confirming the desired result. It appears that it's easier to analytically integrate the combination $\sum_{s>0} S_{\text{ST}}^{(0,0,s)} + S_{\text{new}}^{(0,0)}$ than the individual diagrams (which we did not manage to do).
	
\section{Discussion} \label{sec:discuss}

In this paper, we set out to find the vertices $V_{\text{new}}^{(s_1,s_2)}$ that would complete the formulation of type-A HS Gravity laid out in \cite{Neiman:2022enh}. By computing the gauge variation of the Sleight-Taronna vertices $V_{\text{ST}}^{(s_1,s_2,s_3)}$ in the presence of a DV particle, we fixed $V_{\text{new}}^{(s_1,s_2)}$ in TT gauge, up to gauge-invariant pieces. We then conjectured that the simplest expression $V_{\text{comp}}^{(s_1,s_2)}$ that compensates the gauge variation is in fact the desired $V_{\text{new}}^{(s_1,s_2)}$, packaged together with the product of minimal couplings $S_{\text{min}}^{(s_1)}S_{\text{min}}^{(s_2)}$. We verified this conjecture for the simplest spin configuration $s_1=s_2=0$. In the process, we understood the locality structure of $V_{\text{new}}^{(0,0)}$, and observed that, despite appearances, the double minimal coupling $S_{\text{min}}^{(0)}S_{\text{min}}^{(0)}$ can in fact be captured by a sufficiently-local vertex. We also found that $V_{\text{new}}^{(0,0)}$ can be expressed as a contour deformation of the previously known diagram $\sum_{s>0} S_{\text{ST}}^{(0,0,s)}$.

A number of loose threads remain. Our conjecture, that the expression \eqref{eq:V_comp} indeed encodes the missing $V_{\text{new}}^{(s_1,s_2)}$, should be tested for general spins, and the tests should be made analytic wherever possible. We also need to go beyond TT gauge to general traceless gauge, in order to plug off-shell fields into $V_{\text{new}}^{(s_1,s_2)}$, as required by the full framework of \cite{Neiman:2022enh}. If we are lucky, the existing expression \eqref{eq:V_comp} may already be the correct one, just as the original Sleight-Taronna vertex turned out to be correct in general traceless gauge.

We need to understand whether the relation between $V_{\text{new}}^{(0,0)}$ and contour deformations of $\sum_s S_{\text{ST}}^{(0,0,s)}$ extends to general spins $(s_1,s_2)$. Similarly, we need to understand whether the fact that $S_{\text{min}}^{(0)} S_{\text{min}}^{(0)}$ is also packaged inside $V_{\text{comp}}^{(0,0)}$ extends to general spins. If so, then the framework of \cite{Neiman:2022enh} has fewer distinct diagrams than initially thought. 

Finally, we should extend both \cite{Neiman:2022enh} and our present results to Lorentzian de Sitter space. The prospect that \eqref{eq:V_shift}-\eqref{eq:V_new} would become integrals over the static patch and its horizons is particularly interesting.

\section*{Acknowledgements}

We are grateful to Julian Lang for discussions, and to Tom Wetzstein for insightful comments on the gauge-invariance argument. This work was supported by the Quantum Gravity Unit of the Okinawa Institute of Science and Technology Graduate University (OIST).

\end{document}